\documentclass{aa}  

\usepackage{graphicx}
\usepackage{txfonts}
\usepackage{lipsum}
\usepackage{subcaption}         
                                
\usepackage{lscape}             
\usepackage{placeins}           
\usepackage{natbib}
\bibpunct{(}{)}{;}{a}{}{,}

\begin{document}

   \title{How does solar wind turbulence affect the clumpiness and local generation of Langmuir waves?}

   \author{C.Y. Lorfing\inst{1}\fnmsep\thanks{Corresponding author: camilleyasmina.lorfing@kuleuven.be}
        \and H. Reid\inst{2}
        \and D. P\'i\v{s}a\inst{3}
        \and G. Nicolaou\inst{2}
        \and D. Trotta\inst{4}
        \and V. Krupar\inst{5,6}
        \and J. Magdaleni\'c\inst{1,7}
        }

   \institute{Centre for mathematical Plasma Astrophysics, Department of Mathematics, KU Leuven, Celestijnenlaan 200B, 3001 Leuven, Belgium
   \and Mullard Space Science Laboratory, University College London, Holmbury St. Mary, Dorking RH5 6NT, UK
   \and Institute of Atmospheric Physics, Czech Academy of Sciences, B\u ocní II/1401, 141 00 Prague, Czechia
   \and European Space Agency (ESA), European Space Astronomy Centre (ESAC), Camino Bajo del Castillo s/n, 28692 Villanueva de la Cañada, Madrid, Spain
   \and Goddard Planetary Heliophysics Institute, University of Maryland, Baltimore County, Baltimore, MD 21250, USA
   \and Heliospheric Physics Laboratory, Heliophysics Science Division, NASA Goddard Space Flight Center, Greenbelt, MD 20771, USA
   \and Solar–Terrestrial Centre of Excellence — SIDC, Royal Observatory of Belgium, 1180 Brussels, Belgium
   }

   \date{Received September 30, 20XX}
   
  \abstract
   {Understanding the nature and origin of plasma waves and turbulence in the solar wind plasma is one of the main objectives of the Solar Orbiter mission. The mission aims to help us to understand the sources of solar wind turbulence and how the turbulent energy dissipates and evolves within the heliosphere. The heliosphere is an in-situ laboratory for fundamental plasma physics that cannot be fully, or exactly replicated in laboratory plasma on Earth.}
   {Based on theoretical predictions and observations, this study investigates the link between solar wind density fluctuations and microscopic burstiness or clumpiness of the local plasma and local generation of Langmuir waves using Solar Orbiter in-situ data.} 
   {The focus is on the Langmuir wave intensity, the maximum Langmuir wave amplitude and clumpiness, electron density fluctuations, and the peak intensity of the associated radio emission. We also inspect the evolution of these metrics at increasing heliocentric distance between 0.4 and 1\,au.}
   {We show for the first time that the electron density fluctuations during a Langmuir wave event are correlated with the background plasma turbulence. We also find that the radio emission peak correlates with the peak of the co-temporal Langmuir waves. On the other hand no significant evidence is found that the clumpiness or bursty nature of the Langmuir waves are caused by the density fluctuations during the event even if the clumpiness slightly decreases with heliocentric distance. We observe no dependence of density fluctuations on the solar wind velocity regime.}
   {The Langmuir wave event density fluctuations correlate with the background plasma density fluctuations, which is consistent with the prediction of stochastic growth theory. The radio intensity peak correlates with the co-temporal Langmuir wave peak, indicating the first in-situ evidence consistent with the conversion of Langmuir wave energy into radio emission. The clumpiness index $I$ decreases lightly with heliocentric distance consistent with the prediction that strong density turbulence at larger heliocentric distances produces clumpier Langmuir wave distributions.}


   \maketitle
   \nolinenumbers

\section{Introduction}

How does turbulence in the solar wind plasma affect the clumpiness and generation of  Langmuir waves at different heliocentric distances? ESA's Solar Orbiter, launched in February 2020, measures the transport of energetic particles in the heliosphere and their subsequent plasma emission mechanisms to start answering this long-lasting question in plasma heliophysics. One of its key science objectives is to explore the nature and origin of plasma waves and turbulence and how the turbulent energy is dissipated and evolves within the heliosphere \citep{Muller2020}. 
Electron beams accelerated during solar eruptive events, such as flares and coronal mass ejections (CMEs), escape from the Sun along open magnetic field lines. As they propagate, the electron beams drive Langmuir waves, electrostatic oscillations around the local plasma frequency, through the beam plasma-instability \citep{Ginzburg,Lin1974,Gurnett1981,Reiner2001,White2011,Ratcliffe2014}. These waves can then be converted into electromagnetic radiation, either through nonlinear wave-wave interactions or through linear mode conversion on density inhomogeneities \citep{Krasnoselskikh2019}. The resulting type III solar radio bursts are observed at the local plasma frequency and its second harmonic \citep{Ginzburg,Reiner2001,Reid2014}. The turbulent heliospheric solar wind, through which the type III bursts are propagating, shows density fluctuations over a wide range of scales. This dynamic nature of the solar wind can strongly impact the Langmuir waves and associated type III radio bursts. \\

Whilst number of aspects of plasma turbulence are still largely misunderstood, it is generally accepted that they shape the transport and kinetics of solar electron beams causing the SEP events to be widespread, and isotropic \citep{Laitinen2018, Zaslavsky2024,Waterfall2025}. The spectral index of the turbulence spectrum controls the amount of energy available at the Larmour scale of the particles \citep{Huang2021,Lotz2023,Cavus2026}. This affects the underlying parallel diffusion coefficients \citep{Zimbardo2012,Pucci2016} that modify the particles' distribution function \citep{Subashchandar2025,Xie2026}, and in particular the distribution of electron beams. Individual particle pitch angle scattering shows that the particles' trajectory is not parallel anymore, shifting away from pure quasi-linear theory assumptions \cite[see e.g.][]{Qin2004}. Small-scale scattering counters SEP's guiding-centre drifts along the Parker spiral as they propagate into the heliosphere \citep{Laitinen2025}. The background turbulence acts as a structural catalyst for local particle shock trapping and particle re-acceleration \citep{Guo2021}. The plasma turbulence will therefore affect the local generation of Langmuir waves and associated radio emission \citep{Krafft2019}.\\

The effect of turbulence on the growth of Langmuir waves has been extensively studied using various simulation methods such as Fokker-Planck simulations \citep{Reid2010,Reid2017}, quasi-1D collisionless \citep{Annenkov2025}, 1-D Particle-in-Cell (PiC) \citep{Thurgood2016}, and 2D-3V PiC simulations \citep{Krafft2025}, as well as theoretical models \citep{krafft2013, Krafft2015,Krafft2016,Krafft2017}, and analytical calculations \citep{Volokitin2020}. Energy carried by Langmuir waves and the electron beams that generate them is redistributed by plasma inhomogeneities in the solar wind. The energy redistribution influences the evolution of these plasma processes \citep{volokitin2016} and directly affects how we interpret radio and X-ray emission produced by the same electrons \citep{Ratcliffe2012}.\\

Several numerical studies have examined how density fluctuations affect Langmuir wave generation and associated radio emission. Simulations show that in the weak turbulence regime Langmuir wave growth decreases as the level of background density fluctuations increases \citep{Reid2010}. The Langmuir wave spectra are shaped by atypical diffusion from multiple scattering of the waves on the density fluctuations \citep{krafft2021b}. Simulations comparing an unperturbed solar wind with a turbulent solar wind show that density fluctuations reduce the production of fundamental and harmonic radio emission near the plasma frequency \citep{Li2012}. Similar results are obtained for macroscopic density turbulence along the beam direction \citep{Loi2014}. PiC simulations show that the electromagnetic energy density grows linearly with time, at a rate proportional to the average level of density fluctuations \citep{Volokitin2020} and that density fluctuations affect the generation of harmonic radio emission \citep[first shown by][]{krafft2021a}.\\

Density fluctuations also make Langmuir waves redistribute unevenly in clumps \citep{Reid2017}. Simulations of increasing fluctuation levels ($\Delta n/n = 10^{-1.5}$ to $10^{-5}$) produce increasingly clumpy electric fields \citep{Reid:2017ab}. \cite{Krafft2014} show that the waveforms of Langmuir waves also depends on the fluctuation levels and are supported by STEREO and WIND observations \cite{Krafft2014}. To our knowledge, the clumpiness of Langmuir waves has been modelled and quantified only by \cite{Robinson1992a}, who also called for comparison with in-situ solar wind measurements that remain outstanding.\\

Observations from the ISEE 3 \citep{Lin1981,Lin1986} plasma wave instrument show that Langmuir waves are strongly affected by the density fluctuations  and that their clumpiness is proportional to the level of those fluctuations \citep{Robinson1992}. A study by \cite{Kellogg1999}, which considers two bursts observed by the WIND spacecraft, further supports these results. \cite{Musatenko2007} uses both ISEE 3 and WIND data to show that the growth rate of Langmuir waves is affected by the density-driven fluctuations. The measurements used in this study lacked the cadence to resolve the density fluctuations co-temporally with the wave packets. More recently, and closer to the Sun, first measurements from Parker Solar Probe (PSP) \citep{Moncuquet2020,Zank2022,Mondal2026,Yu2026} show calculations of density fluctuations to be in agreement with STEREO remote sensing observations and Monte Carlo simulations \citep{Krupar2020}. 
\cite{Henri2011} use the STEREO spacecraft potential as a density probe to show the first quantitative link between plasma density and electric field fluctuations quantifying Langmuir waves. This study was a proof-of-concept but limited to 1\,au. PSP measurements however, range between 0.1 and 0.25\,au, and now allow the study of the evolution of solar wind turbulence with heliocentric distance closer to the Sun than ever before \citep{Telloni2021,Silwal2025,Gonzalez2026}.\\

Recent work by \cite{Krupar2025} on Cluster-4 observations show that density inhomogeneities and fluctuations cause appearance of striae on the spectrum of type III solar radio bursts. This is new observational evidence that turbulence affects the propagation of solar electron beams, and in consequence the generation of associated Langmuir waves. The temporal resolution of observations prior to Solar Orbiter and PSP was not sufficient to allow analysis of the impact of the electron plasma density fluctuations on Langmuir wave generation. Recent PSP studies of wave-particle interactions have focused on ions and Alfv\'en waves rather than on electron density fluctuations and Langmuir waves \citep{Zank2024,Zhang2025,Yogesh2025}. Solar Orbiter's Radio Plasma Wave instrument (RPW) provides novel measurements of the plasma electron density and the Langmuir wave spectrum, at higher temporal resolution than ever before. That opens new possibilities for systematic comparison of the observations and simulations.\\

The present study shows how Solar Orbiter's high-resolution plasma measurements facilitate the in-depth study of solar wind electron density fluctuations and plasma emission mechanisms on small timescales. Our statistical analysis of 54 events, from November 2020 to June 2025, exploits Solar Orbiter's co-temporal measurements of Langmuir wave characteristics and solar wind plasma conditions. 

\section{Instruments and Data}
 
This study is based on 54 events observed by Solar Orbiter \citep{Muller2020} between November 2020 and June 2025, and at radial distances ranging from 0.4 to 1\,au. The Radio Plasma Wave instrument (RPW) \citep{Maksimovic2020}, the Solar Wind Analyser (SWA) \citep{Owen2020}, the Energetic Particle Detector (EPD) \citep{Rodriguez-Pacheco2020}, and the Magnetometer (MAG) \citep{Horbury2020} provide simultaneous observations of solar radio emission, Langmuir waves, the background solar wind properties, solar energetic particles, and the magnetic field from the same spacecraft. 

\subsection{RPW Data}
RPW measures electromagnetic fields, Langmuir wave spectra and the spacecraft potential. The plasma frequency, derived from the electric-field data, gives the background solar wind electron density. The different sensors have both a survey NORMAL and BURST mode. Langmuir wave spectral densities are measured from DC to 16.4\,MHz. The Low Frequency Receiver (LFR) and the Thermal Noise Receiver (TNR) measures power spectral density at frequencies up to 1024\,kHz as well as the plasma frequency. The absolute background plasma density is calculated directly from the electron plasma frequency identified in the TNR spectra and allows us to locate the frequency range where Langmuir waves can be expected \citep{Khotyaintsev2021}. The High Frequency Receiver (HFR) measures frequencies between 0.4 and 16.4\,MHz \citep{Maksimovic2020,Vecchio2021}. \citet{Maksimovic2021} alert that some frequency channels in the different receivers show contamination from spacecraft-related interference. When contamination is observed, the signal is interpolated without significant impact on the analysis of radiospectrograms. Otherwise, clean channels are used. The Biasing Unit (BIA) uses the absolute background density to dynamically calibrate the spacecraft potential it monitors and yields continuous and high-cadence electron density datasets that resolve micro-scale solar wind turbulence we are interested in in this study. The Time Domain Sampler (TDS) measures the waveform of Langmuir waves at frequencies up to 100 or 200\,kHz, including on-board calculated TDS-STAT data. TDS-STAT collects information about each 62.5-ms-long electric field snapshot measured every second, and provides RMS amplitude every 16 seconds \citep{Soucek2021}.

\subsection{SWA, MAG, and EPD}

SWA is comprised of three different sensors, amongst which the Electron Analyser System (EAS) and the Proton-Alpha Sensor (PAS) are of interest in this study \citep{SWA}. From EAS measurements we construct velocity distribution functions of the particles from which we can estimate properties of particles in the solar wind like temperature, density, and velocity. EAS measures electrons from 1\,eV to 5\,keV. This enables the characterisation of the solar wind conditions at the spacecraft co-temporal with the local generation of Langmuir waves. PAS measures the 3D ion distribution functions in the solar wind between 200\,eV and 20\,keV. Measurements are taken every 4 seconds, with some burst mode optimisation from 2024 onwards in the nominal and extended science phase, over 9 elevation angles, 11 azimuthal angles and a 96-channel energy matrix that can be sub-sampled down to 32 or 48 energy channels to save telemetry during some operations. By determining these distribution functions, it computes the traditional density, velocity and temperature of the protons in the solar wind \citep{Owen2020, Rouillard2020}.\\ 

MAG measures the heliospheric magnetic field vector up to 128\,Hz. Beams of solar energetic electrons, responsible for Langmuir wave generation and subsequent radio emission, stream away from the Sun along open magnetic field lines. The pitch angle calculated using the magnetic field from MAG will confirm if Solar Orbiter is measuring events along the open magnetic field lines and how this influences our observations \citep{MAG}.\\

EPD measures electron distribution functions of solar electrons through three energy-range dependent detectors with a 1\,s maximum time-resolution. The SupraThermal Electrons and Protons (STEP) detector is of interest in this study and measures electrons between 2 and 80\,keV. Its 15 pixels create a FOV centred on the Parker Spiral (28\,$^{\circ}$x54\,$^{\circ}$) \citep{Rodriguez-Pacheco2020}. The detector underwent a restructuring of the data structure and binning of the energy channels in October 2021. Prior to that date, the electron flux was detected over 48 energy channels every 10\,s, after the same data has been measured over 32 channels every 1\,s. EPD-STEP data is used to construct the pitch-angle distributions (PAD) in combination with MAG B-field measurements. 

\subsection{Data repositories}

The L2 RPW-TDS, RPW-TNR, SWA-PAS, EPD-STEP as well as L3 RPW-BIA data files, were retrieved from the Solar Orbiter Archive (SOAR)\footnote{{https://soar.esac.esa.int/soar/}} website. 

\section{Methodology}
\subsection{Event selection and timing}

We select 54 type III solar radio burst events observed by Solar Orbiter between November 2020 and June 2025 spanning distances between 0.4 and 1\,au that have associated Langmuir waves locally generated at the spacecraft (for more details see Appendices \ref{appendixB} and \ref{appendixC}). We manually explore several years of data using the PSP-CROCS\footnote{{https://parker.gsfc.nasa.gov/crocs.html}} tool between June 2020 and June 2025 to identify days where type III solar radio bursts associated with Langmuir waves are measured by Solar Orbiter's RPW. Once this initial condition is met, we explore the availability of co-temporal data products from the SWA, EPD and MAG instrument suites. If all the above conditions are met, the event is selected.\\

\subsection{Speed-based classification of the observed events}
\label{swvcalc}

We use SWA-PAS measurements to calculate the solar wind velocity and identify what regime we are in for each event. The mean velocity $v_{mean}$ is calculated as the mean of the bulk velocity $v_{bulk}$ = $\sqrt{v_{RTN}}$ where $v_{RTN}$ is the proton speed determined from the SWA-PAS ground moments. We characterise a wind with $v_{mean} <$ 400\,km/s as slow solar wind, $v_{mean} >$ 550\,km/s as fast solar wind, and velocities between these two reference values as intermediate solar wind or transition region. It is important to note that for three events that lie below 300\,km/s, PAS misflags measurements and the density calculations are erroneous, as part of the distribution function is missed. Since the velocity is obtained from the magnitude of a 3D velocity vector, we calculate the uncertainty on $V_{SW}$ as the standard deviation of all velocity measurements captured over that time interval. We also handle missing SWA-PAS data and use a conservative default uncertainty of 20\,km/s based on typical solar wind fluctuations.

\subsection{Density fluctuations}
\label{densityfluct}

We use a combination of SWA-PAS, and RPW-BIA measurements to characterise the density turbulence of the background solar wind during each Langmuir wave event. An event is identified by a Langmuir wave flux enhancement of at least two orders of magnitude above the background in RPW-TNR flux spectrograms. We extract the electron density time-series over the event window and retain only physically valid samples (no fill values). 
To decompose the turbulence by scale, we apply a fourth-order Butterworth bandpass filter to the density time series and compute the relative density fluctuations in three frequency bands. 

\begin{equation}
\frac{\delta n}{n}\bigg|{[f_1, f_2]} = \frac{\sigma(n{[f_1,f_2]})}{\langle n \rangle},
\end{equation}

where $n_{[f_{1},f_{2}]}$ is the bandpassed-filtered density and $\langle n \rangle$ is the mean density over the event window. The three bands are defined as: low frequency (1/300 - 1/60\,Hz corresponding to 1-5\,min scales), mid-frequency (1/60-1/5\,Hz for 5-60\,s scales), and high-frequency (1/5\,Hz to the Nyquist limit for the sub-5\,s scales). The upper cutoff of each band is clamped to the 0.95 times the Nyquist frequency to avoid filter instability near that value. At RPW-BIA cadence of $\sim$16\,Hz, the Nyquist limit is $\sim$8\,Hz, making sub-second density structure accessible. If the data is too sparse for reliable bandpass filtering ($N$ < 100 samples), the method falls back to a broadband estimate using the standard deviation of the raw density normalised by its mean over the event window. We select the highest frequency band because at these frequencies the Langmuir wave packet modulation responds to density structures at scales closer to the wave packet itself, not the large-scale background. The uncertainty on $\delta n/n$ is propagated analytically through the standard error on the numerator and denominator in quadrature.\\

Some events suffer from data gaps in the BIA electron density due to unreliable spacecraft potential measurements. In such cases, SWA-PAS proton density measurements are used as a proxy. The validity of this substitution is detailed in Appendix \ref{appendixDensity}.

Electron density fluctuations at around a few Hz are a useful but indirect proxy for Langmuir wave activity whose approximation depends on two factors: the physical scale being sampled and the causal link assumed between the fluctuations and the waves. In the solar wind, a spacecraft like Solar Orbiter samples a quasi-stationary flow \citep{Maksimovic2020}. Assuming a solar wind velocity $V_{sw}$ = 400 km/s around 1\,au, a few Hz correspond to scales around 100-200\,km, close to the ion inertial length and the proton gyroradius \citep{Chen2014}. It lies near the spectral break between the inertial and kinetic ranges of solar wind turbulence, two orders of magnitude larger than the electron inertial length and four orders of magnitude larger than the Debye length \citep{Bruno2019}. Langmuir waves being electrostatic oscillations around the electron plasma frequency, its wavelengths range between tens and hundreds of Debye lengths. The few-Hz density fluctuations are therefore not Langmuir waves, nor do they resolve the same spatial scales but belong in the ion-kinetic range and are ubiquitous whether or not Langmuir waves are present. We assume that Langmuir waves, once excited by suprathermal electron beams, are strongly shaped by the ambient density structure. The Langmuir wave-packets are refracted or trapped in density fluctuations and the wave’s frequency and wavenumber evolve as it propagates through the inhomogeneity. Several non-linear processes like instabilities or Langmuir wave damping also amplify or generate density perturbations at significantly lower frequencies.\\

We take into account the role certain potential limitations in our analysis: if the density is derived from spacecraft potential, instrumental response and cadence can limit the reliability of the few-Hz band \citep{Khotyaintsev2021}. Furthermore wave-packet durations (milliseconds to tens of milliseconds) and amplitudes can vary strongly within a single low-frequency structure \citep{Soucek2021}. 

\subsection{Clumpiness}

The burstiness of Langmuir wave activity within an event is quantified by a clumpiness index derived from the RPW-TDS survey statistics. The RPW-TDS STAT data product provides the root-mean-square electric field amplitude for each triggered snapshot across the survey interval. For each Langmuir wave event as defined in Section \ref{densityfluct}, we extract all STAT snapshots within the Langmuir wave event window and compute the clumpiness index $I$ as a coefficient of variation of the snapshot amplitudes:

\begin{equation}
    I = \frac{\sigma(A)}{\langle A \rangle}
\end{equation}

where $A$ is the set of RMS amplitudes of all snapshots within the event window, $\sigma(A)$ is their standard deviation, and $\langle A \rangle$ is their mean. A high $I$ value indicates large snapshot-to-snapshot variability in the wave amplitude, representative of a bursty and intermitted wave field, while a low $I$ value indicates a sustained and near-uniform emission. This approach is more robust than a single-snapshot estimate as it characterises the amplitude variation across the full event duration rather than the intermittent modulation structure of one wave packet. The number of snapshots contributing to each estimate is recorded and reported, as events with fewer snapshots carry a higher uncertainty.

Like the density fluctuations, the uncertainty on the clumpiness index $I$ is propagated analytically.

\subsection{Associated radio emission}

Studying the peak of the radio emission allows us to extract energy density, amplitude, and turbulence information about the co-temporal Langmuir waves \citep{Thejappa2012,Reid2014}. The RPW-TNR measures the spectral power of type III solar radio bursts, providing an independent estimate of the electron density using the plasma frequency. To do so, the quasi-thermal noise representing the calm background is subtracted from the event power to measure exclusively the flux contributing to the type III burst. We extract the solar dynamic spectrum for each event from RPW-TNR voltage power spectral density data and rely on RPW-BIA or SWA-PAS plasma density measurements.\\

The Langmuir wave spectrum is extracted from the radio spectrum following the method in \cite{Lorfingetal2023} and detailed in Appendix \ref{appendixB}, where the radiospectrogram is integrated around the plasma frequency derived from the plasma density. As a result, we obtain a Langmuir wave spectrum showing Langmuir wave intensity [V$^{2}$/Hz] against time. The peak of the locally generated Langmuir wave event is then identified as the maximum Langmuir wave intensity on the Langmuir wave spectrum. We then find the peak intensity of the associated type III solar radio burst at the time of the maximum of the Langmuir wave generation from the RPW-TNR obtained radiospectrogram. This means that at the time of the Langmuir wave peak, we identify the maximum of the radio emission. Since the wave-wave interactions are one of the mechanisms that can subsequently produce type III solar radio bursts, we expect a correlation in the intensity of the Langmuir waves observed and the strength of the radio emission.\\

The uncertainty on the peak flux represents the fluctuations in the TNR background during a Langmuir wave event. We calculate this uncertainty as the standard deviation of the flux in the frequency-time interest window and normalise it by $\sqrt{N}$ where $N$ is the number of spectral samples. This captures the RPW-TNR's sensitivity as well as the stability of the plasma emission. 

\subsection{Pitch angle}
\label{PA}

The pitch-angle (PA) associated with each pixel is
determined using the local B-field measurements from MAG, with electron fluxes for overlapping pixels averaged in PA space \citep{WimmerSchweingruber2020}. The electron PA distributions are obtained using a combination of EPD-STEP and MAG data, where MAG data is downsampled to the EPD-STEP resolution. Details of the method used in this study to obtain the PADs can be found in \cite{Lorfingetal2023}, based on the work by \cite{Yang2020,WimmerSchweingruber2021,Yang2023}

\section{Observations}
\subsection{Electron density fluctuations and solar wind turbulence}
\label{edf}

\begin{figure}
    \centering
    \includegraphics[width=0.95\linewidth]{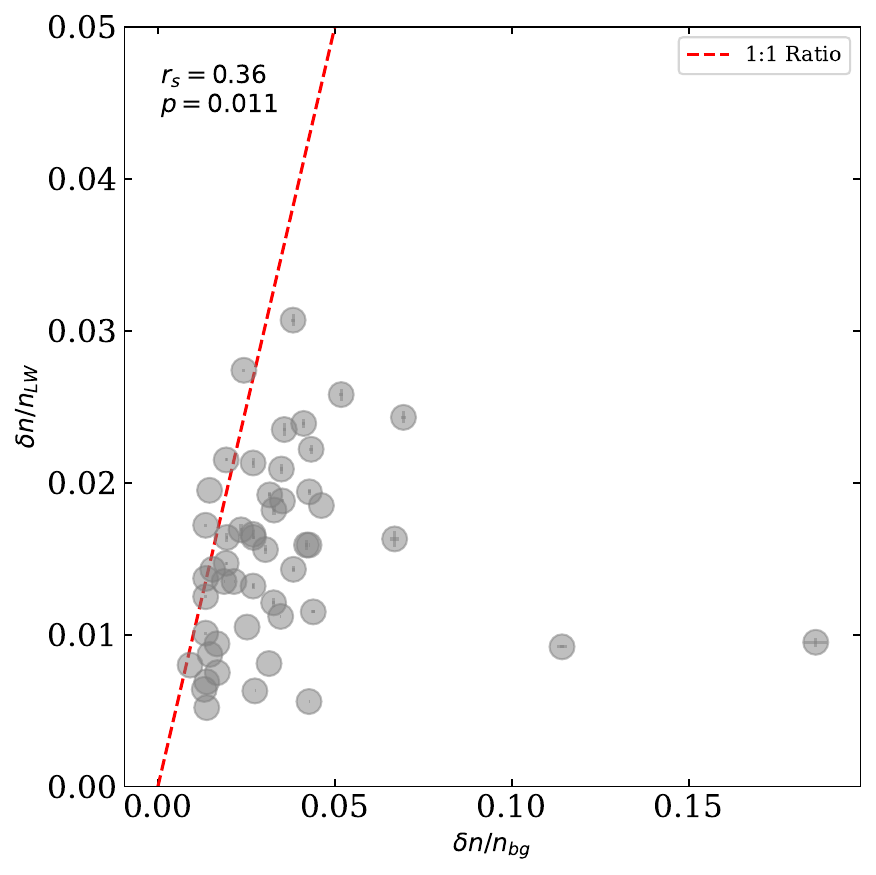}
    \caption{Electron density fluctuations at time of a Langmuir event $\delta n/{n}_{LW}$ versus electron density fluctuations over a calm period $\delta n/{n}_{bg}$ for the 54 events measured in this study. The red diagonal dotted line is the 1:1 ratio.}
    \label{fig:eventcalm}
\end{figure}

For each event, the electron density fluctuations are measured between the start and end times of the Langmuir wave event and are noted $\delta n/{n}_{LW}$.  The fluctuations are also measured over a calm period the same day, where the calm period is characterised by the absence of strong type III radio emission over 30 mins, and Langmuir waves on the radiospectrogram and noted $\delta n/{n}_{bg}$. These events are each represented by a grey point shown on Figure \ref{fig:eventcalm}. The diagonal dotted red line is a 1:1 ratio, around which are concentrated the majority of the events. The background density fluctuations range from 5$\times10^{-3}$ to 8.5$\times10^{-2}$  with two outlier points at 1.1$\times10^{-1}$ (January 2, 2025) and 1.8$\times10^{-1}$ (April 15, 2024) while the event density fluctuations range from 1$\times10^{-3}$ to 2.6$\times10^{-2}$. We can associate the outlier points with the presence of faint type III solar radio emission on the RPW-TNR radiospectrogram throughout the day for these events.

\subsection{Clumpiness index of the Langmuir waves}
\begin{figure}
    \centering
    \includegraphics[width=0.95\linewidth]{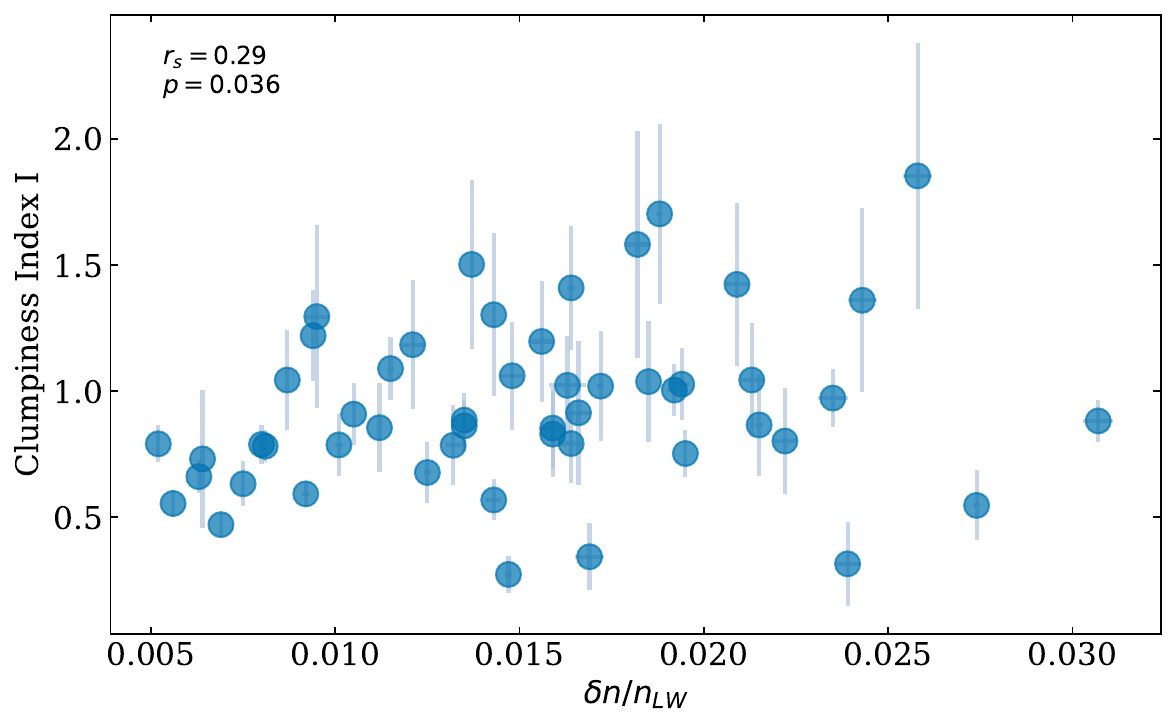}
    \caption{Clumpiness index $I$ versus electron density fluctuations at the time of event $\delta n/{n}_{LW}$ for 54 events in this study.}
    \label{fig:clumpdnn}
\end{figure}

Figure \ref{fig:clumpdnn} shows how the clumpiness index $I$ varies as a function of the electron density fluctuations at the time of event $\delta n/{n}_{LW}$. $\delta n/{n}_{LW}$ ranges between 1.1$\times10^{-2}$ and 6.4$\times10^{-2}$ and $I$ varies between 0.3 and 1.8.

\subsection{Relation to the subsequent radio emission}
\begin{figure}
    \centering
    \includegraphics[width=0.95\linewidth]{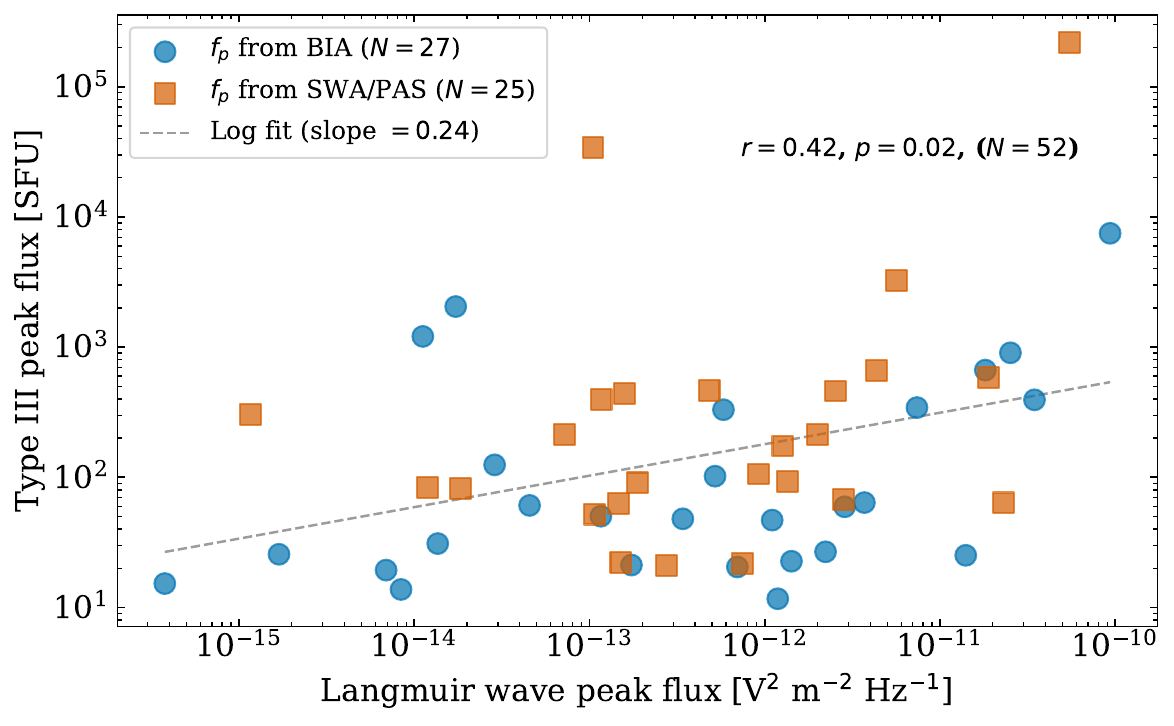}
    \caption{Peak of the type III radio flux [SFU] versus Langmuir wave peak flux [V$^{2}$m$^{-2}$Hz$^{-1}$] associated with each event for 52 out of the 54 events in this study. Events in blue use the density measurements from RPW-BIA, events in red use the density measurements from SWA-PAS. The integration band to extract the Langmuir wave spectrum is between 85\% and 115\% of the plasma frequency.}
    \label{fig:dnnradio}
\end{figure}

The peak radio flux is identified as the maximum value of the flux intensity at the time of the peak Langmuir wave flux associated with each event in this study ranging from 10 to 10$^{6}$\,SFU and the peak of the Langmuir wave flux between 10$^{-16}$ and 10$^{-10}$\,V$^{2}$m$^{-2}$Hz$^{-1}$ is shown on Figure \ref{fig:dnnradio}. 

\subsection{Solar wind velocity}

\begin{figure}
    \centering
    \includegraphics[width=0.95\linewidth]{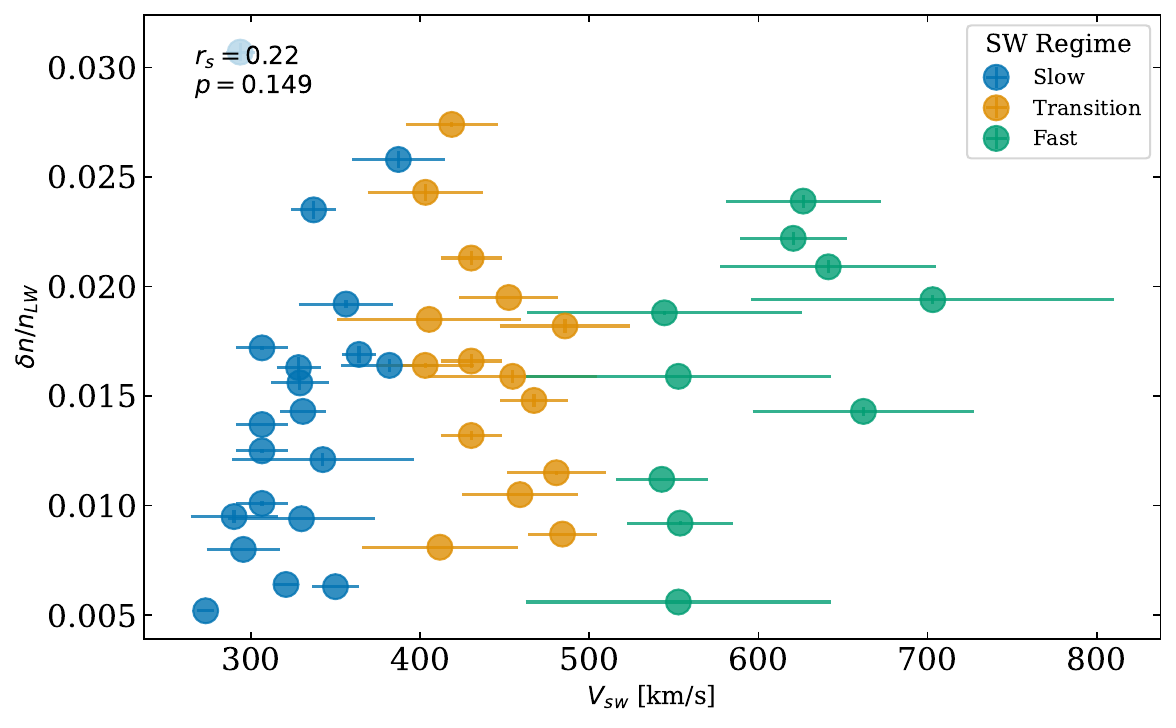}
    \caption{Solar wind velocity $V_{SW}$ versus electron density fluctuations $\delta n/{n}_{LW}$ for 54 events in this study. Slow solar wind events are identified in blue, transition region solar wind events are identified in orange, and fast solar wind events are identified in green.}
    \label{fig:vswdnn}
\end{figure}

In Figure \ref{fig:vswdnn}, we show the solar wind velocity of the background plasma for each event measured by SWA-PAS versus the electron density fluctuations at the time of the Langmuir wave event measured by the RPW-TNR. As detailed in Section \ref{swvcalc}, $V_{SW}$ is split into three solar wind regimes: $V_{SW}$ < 400\,km/s (blue),  400 < $V_{SW}$ < 550\,km/s (orange), and $V_{SW}$ > 550\,km/s (green). Events selected in this study display solar wind velocities over all three regimes from 273 to 703\,km/s. 

\subsection{Heliocentric distance}

\begin{figure}

\includegraphics[width=0.95\linewidth]{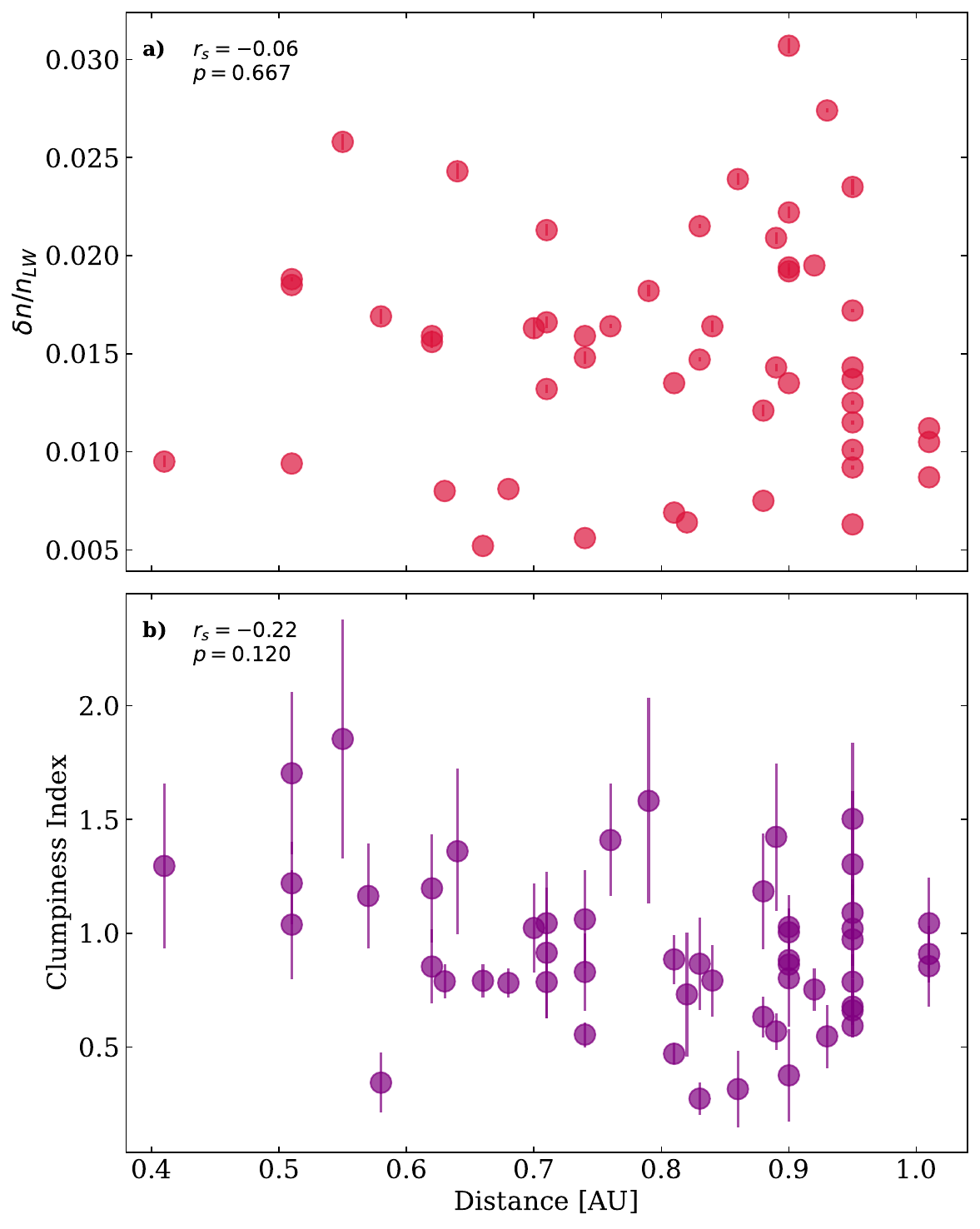}

\caption{Electron density fluctuations at the time of the Langmuir wave event $\delta n/n_{LW}$ (a), and clumpiness index $I$ (b) as a function of heliocentric distance [au] for the 54 events in this study. $\delta n/n_{LW}$ is computed over the same fixed frequency range at all distances. Because the ion-scale break frequency decreases with distance from the Sun, this range may probe somewhat different physical scales at different distances. Error bars on the top plot are existing but lie within the size of the data point.}
\label{distfigure}

\end{figure}

We investigate the role of heliocentric distance in the evolution of the studied metrics like the electron density fluctuations $\delta n/{n}_{LW}$ (Figure \ref{distfigure} a)) and the clumpiness index $I$ (Figure \ref{distfigure} b)). Close to the Sun, the plasma is denser and more turbulent, while at 1\,au the electron density gradient has decreased significantly \citep{Bemporad2017}. The role of the transport effects on the propagation of the parent solar electron beam, and subsequent production of Langmuir waves and radio emission, is also non-negligible.

\section{Discussion}

We observe Langmuir waves and associated type III solar radio bursts at different heliocentric distances between 0.4 and 1\,au over a period of 5 years. For each event we study the electron density fluctuations of the background heliospheric plasma $\delta n/{n}_{bg}$, the same fluctuations during a measured Langmuir wave event $\delta n/{n}_{LW}$, the Langmuir wave clumpiness index $I$, and the solar wind velocity $V_{SW}$. These results are shown on Figures \ref{fig:eventcalm}-\ref{distfigure}.\\

Previous simulation work by \cite{Reid2010} show that in the weak turbulence regime, the level of Langmuir wave growth is inversely proportional to the level of background electron density fluctuations. Motivated by these theoretical results, we use Solar Orbiter in-situ observations of the solar wind plasma for 54 SEP events between November 2020 and June 2025. We compare the background electron density fluctuations $\delta n/{n}_{bg}$ over a calm period to the same fluctuations during an locally measured Langmuir wave event $\delta n/{n}_{LW}$. We observe a correlation between the density fluctuation levels during the Langmuir wave events and the preceding calm background intervals ($r_{s}$=0.36, $p$=1.1$\times10^{-2}$), possibly driven down by two outlier points seen on Figure \ref{fig:eventcalm} (April 15, 2024 and January 2, 2025) that show a significantly higher $\delta n/{n}_{bg}$ of 0.11 and 0.18 respectively. Excluding the two rogue data points, our results indicate that the turbulence levels measured during Langmuir wave events are largely dictated by the ambient state of the solar wind rather than being locally generated by the electron beam itself. As mentioned in Section \ref{edf}, we explain the origin of those outlier points by the presence of very faint and nearly indistinguishable radio emission during the 30\,min time period chosen as reference for the calm background. This highlights the importance of the choice of the calm period for comparison with the Langmuir wave event density fluctuations. The low $p$-value suggests that the background plasma environment is a strong predictor of the fluctuation scales available to interact with the beam. We see that while some events have slightly higher errors in the measurements of the background electron density fluctuations $\delta n/{n}_{bg}$, they remain below a percentage error of 5\%.\\

The level of Langmuir wave density fluctuations does not seem to follow that of the background density fluctuations, independently of the heliocentric distance, as shown in Figure \ref{distfigure} a). We find no significant radial evolution of the density fluctuation level within the distance range covered by Solar Orbiter in this study ($r_{s}$=-0.06, $p$=0.667). The near-zero correlation suggests that the relative amplitude of turbulence remains roughly constant as the solar wind expands. This provides a uniform turbulent backdrop for Langmuir wave growth throughout the inner heliosphere from 0.4 up to 1\,au in agreement with previous work by \cite{Marsch1990} and \cite{Robinson1993}. It would however be interesting to complement those observations with PSP observations between 0.1 and 0.24\,au based on the results of turbulence evolution with heliocentric distance from \cite{Telloni2021,Silwal2025,Gonzalez2026}.\\ 

Motivated by the study by \cite{Robinson1992} looking at the clumpiness of Langmuir waves from ISEE 3 observations, we calculate the clumpiness index of Langmuir waves $I$ for the 54 events in our study. We compare them with the density fluctuations during the Langmuir wave event $\delta n/{n}_{LW}$ as shown in Figure \ref{fig:clumpdnn}. We find that there exists a correlation between wave clumpiness and density fluctuation levels ($r_{s}$=0.29, $p$=0.036) as shown on Figure \ref{fig:eventcalm}. While stochastic growth theory (SGT) suggests that density irregularities should drive the bursty nature of Langmuir waves, our results indicate that at these specific scales, $\delta n/{n}_{LW}$ may not be the primary driver of the clumpiness, or perhaps the relationship is occulted by other plasma parameters not accounted for in this analysis such as the magnetic field geometry even if the high temporal resolution offered by Solar Orbiter measurements allow us to explore these metrics with a higher precision than ever before \citep{Henri2011}. The clumpiness index in this study is derived from the TDS-STAT data product which provides statistics such as RMS computed over an evaluation period of typically 16 snapshots. Each snapshot lasts around 62.5\,ms and is measured at a cadence of 1 per second, resulting in a duty cycle of about 6\% and an effective time resolution of 16\,s. Short and intermittent Langmuir wave packes may therefore also only be partially sampled, and the clumpiness index should be interpreted with this in mind. Future work could also asses the clumpiness with the TDS-MAMP product, and could test the present results against the TSD-TSWF waveform data.\\

\cite{Reid2017} simulations show that Langmuir waves are expected to distribute unevenly in clumps due to the turbulent nature of the solar wind. In-situ measurements by spacecrafts like Helios, Solar Orbiter, or PSP show that $\delta n/{n}$ in the inner heliosphere is not constant, and that it usually increases toward the Sun \citep{Kellogg1980,Celnikier1983,Celnikier1987,Bale2019,Krupar2020,Telloni2021,Silwal2025,Gonzalez2026}. The intermittency and amplitude of density structure appear to grow at smaller heliocentric distances, which according to SGT \citep{Robinson1992,Cairns1999} would favour clumpier Langmuir wave fields. SGT states that the Langmuir field is clumpy when the growth rate fluctuates around marginal stability, and the level of density-induced fluctuations in the wave growth rate depends on those same fluctuations $\delta n/{n}$. We therefore expect clumpier Langmuir wave events at shorter heliocentric distances and remind that a higher background density alone does not imply larger $\delta n/{n}$. We note however that a complete characterisation of turbulence strength would additionally require magnetic field measurements, which are beyond the scope of the present work. Figure \ref{distfigure} b) shows that there is a negative correlation between Langmuir wave clumpiness index and heliocentric distance ($r_{s}$=-0.22, $p$=0.120). As the spacecraft moves away from the Sun, the waves appear slightly less clumpy or bursty. This trend could indicate that the parent electron beam from which these Langmuir waves originate becomes more unstable as it propagates through the heliosphere, or that the cumulative effect of plasma inhomogeneities on wave growth becomes more pronounced at larger heliocentric distances. We also add that the position of the spacecraft within the electron beam cross section plays a significant role in measuring Langmuir events at their full intensity and influences heavily our results. These Solar Orbiter observations seem to be in line with both what we anticipate and what was theorised by previous simulation work. Equally, extending the analysis to shorter heliocentric distances using PSP measurements would allow us to confirm the observed trend.\\

One of the plasma emission mechanisms that generates type III solar radio bursts around the local plasma frequency is linear-mode conversion of Langmuir waves \citep{Krasnoselskikh2007,Voshch2015}. For this reason, only events in which both the type III radio burst and the associated Langmuir waves were measured simultaneously by Solar Orbiter were included in this study. To date, the relationship between type III burst intensity and the frequency location of the emission peak has remained unexplored. Here, we examine how the peak of the solar radio emission evolves as a function of Langmuir wave intensity, under the hypothesis that a Langmuir wave of a given intensity will produce proportionally intense radio emission. This hypothesis is supported by data from 52 of the 54 events analysed and shown in Figure \ref{fig:dnnradio} where the peak of the Langmuir wave spectrum and the co-temporal peak of the type III radio flux exhibit a moderate positive correlation ($r_{s}$=0.42, $p$=0.01). We notice four outlier points with high peak type III fluex relative to the associated Langmuir wave flux on Figure \ref{fig:dnnradio} that seem to be driving the correlation down (April 15, 2022; September 11, 2023; April 21, 2025; and April 27, 2025). In the interest of understanding if this observation is a projection effect, we calculate the PAD for the four events for keV electrons. We use the PAD to identify the proportion of the solar energetic electron beam that is centered on the observation of Solar Orbiter. Since Langmuir waves are generated along the propagation path of the electron beam, we can assume that it is the same proportion and strength of Langmuir waves that will be detected by the spacecraft antennas as $\delta n/{n}$ remains largely constant in the fast solar wind. We find that for these events, only part of the electron beam is detected by the EPD-STEP and by association, only a fraction of the enhanced Langmuir wave flux is correctly captured by the RPW at the spacecraft since the magnetic field is misaligned with Solar Orbiter. We consequently explain the lower measured Langmuir wave peak flux for these events by the misalignment of the parent electron beam with the detection field-of-view of EPD and RPW, as well as the configuration of the spacecraft along the Parker Spiral.\\

As described in Section \ref{swvcalc}, we classify the solar wind into three regimes identified in blue (slow), orange (transition), and green (fast) on Figure \ref{fig:vswdnn}. The slow solar wind is characterised by significantly higher mean densities compared to the fast solar wind, yet it also exhibits considerably larger relative density fluctuations $\delta n/n$, while the fast solar wind displays systematically lower compressibility overall. Using Ulysses dual-frequency ranging measurements below 0.2\,au, \cite{Woo1995} show that $\delta n/n$ reaches approximately 20\% in the slow solar wind near the neutral line, dropping to as low as 1\% in the fast solar wind, a factor of $\sim$30 difference. This contrast in compressive turbulence between the two regimes was further established with Helios data by \cite{Marsch1990}, who showed that compressive turbulence in low-speed flows is more fully developed and intense, with radially invariant spectra, whereas fast stream turbulence evolves with heliocentric distance. However, we notice in Figure \ref{fig:vswdnn} that it is not the case. The 54 events are not evenly distributed across all three solar wind regimes, with fewer events in the fast solar wind regime. The fluctuation level $\delta n/{n}_{LW}$ appears to show some correlation with the bulk solar wind velocity $V_{SW}$ ($r_{s}$=0.22, $p$=0.149). Although different solar wind regimes often exhibit different turbulence profiles, our findings suggest that the normalised magnitude of density fluctuations does not vary systematically with $V_{SW}$ for this set of events.\\   

\section{Conclusion}

We analyse electron density fluctuations $\delta n/n$, the Langmuir wave clumpiness index $I$, solar wind velocity $V_{SW}$, and peak intensity of the associated type III radio emission for 54 events detected by Solar Orbiter's four in-situ instruments between November 2020 and June 2025. We show that electron density fluctuations at the time of the Langmuir wave event $\delta n/n_{LW}$ correlate with background plasma density fluctuations, consistent with the prediction of SGT that Langmuir wave growth rate inhomogeneities are governed by ambient density fluctuations \citep{Robinson1993}. In agreement with simulations \citep{Reid2017} and previous observations \citep{Robinson1992}, the clumpiness index $I$ shows a moderate positive trend with density fluctuations during a Langmuir wave event. The clumpiness index $I$ decreases slightly with heliocentric distance ($r_{s}$=-0.22, $p$=0.120) consistent with the prediction that enhanced density turbulence at larger heliocentric distances produces clumpier Langmuir wave distributions \citep{Reid2017}. We do not observe a significant trend between $\delta n/n_{LW}$ and increasing distance from the Sun. Lastly, the peak of the radio intensity correlates with the co-temporal peak of the Langmuir waves associated with it, showing for the first time in-situ that Langmuir wave intensity translates into subsequent radio intensity ($r_{s}$=0.42, $p$=0.020). Finally, the PAD for the majority of events show strong magnetic connectivity along the Parker spiral, confirming that the derived metrics reflect intrinsic properties of the events rather than connectivity effects.\\

This study will be extended to events recorded after June 2025, as Solar Orbiter moves outside the ecliptic plane and begins sampling the solar wind at higher latitudes than previously achieved. In the interest of analysing the evolution of the metrics studied in this paper, it would be equally relevant to extend this study to heliocentric distances closer to the Sun using readily available PSP data between 0.1 and 0.24\,au.

\begin{acknowledgements}
Solar Orbiter is a mission of international cooperation between ESA and NASA, operated by ESA. Solar Orbiter Solar Wind Analyser (SWA) data are derived from scientific sensors that have been designed and created, and are operated, under funding provided in numerous contracts from the UK Space Agency (UKSA), the UK Science and Technology Facilities Council (STFC), the Agenzia Spaziale Italiana (ASI), the Centre National d’Etudes Spatiales (CNES; France), the Centre National de la Recherche Scienti que (CNRS; France), the Czech contribution to the ESA-PRODEX program, and NASA. The RPW instrument has been designed and funded by CNES, the Centre National de la Recherche Scientifique (CNRS), the Paris Observatory, the Swedish National Space Agency, ESA PRODEX, and the participating institutes.\\

H.R. acknowledges UKSA grant Nos. ST/X002012/1, UKRI980, and STFC grant No. ST/W001004/1.\\

J. M. acknowledges the financial support by the BRAIN.be project SWIM, University start-up grant 3E220031 and the FEDtWIN project PERIHELION. J.M. and C.Y.L. acknowledge the financial support of the University C1-project C16/24/010, UnderRadioSun.\\

C.Y.L. thanks George Chahir for his invaluable advice over the manuscript.\\

The authors thank the anonymous referee for the insightful
comments that helped improve this manuscript.\\
      
\end{acknowledgements}

\bibliography{bib}{}
\bibliographystyle{aa}

\begin{appendix}
\label{eventcatalogue}

\nolinenumbers

\section{BIAS and PAS density equivalence}
\label{appendixDensity}

\begin{figure}[!ht]
    \centering
    \includegraphics[width=0.9\linewidth]{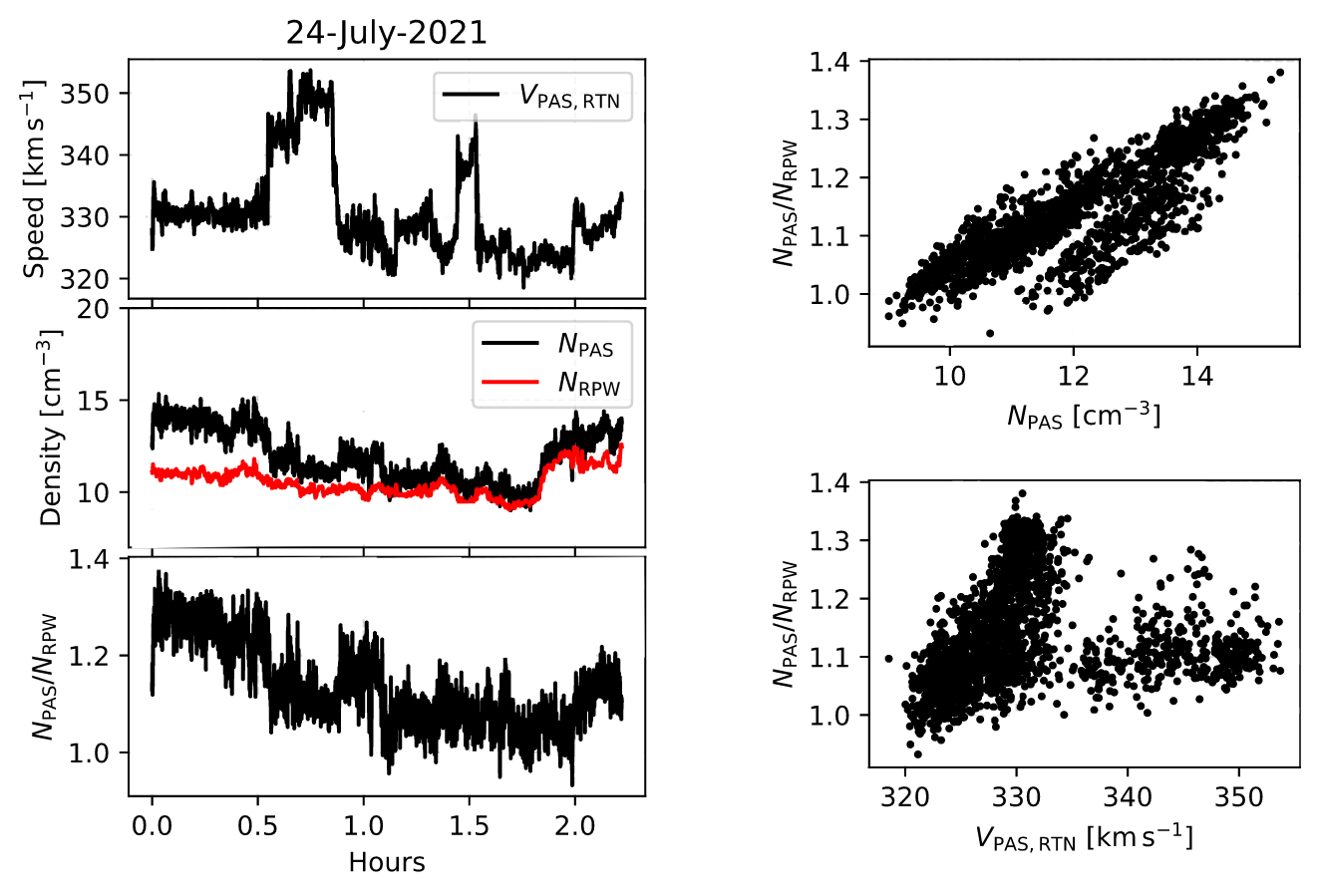}
    \caption{Comparison of local plasma electron densities measured by both SWA-PAS and RPW-BIA for an example event on 2021 July 24.}
    \label{densitycomparisonplot}
\end{figure}

In Section \ref{densityfluct}, we establish the primary use of the electron density data from RPW-BIA. However, to ensure maximum data coverage for events where RPW-BIA observations are unavailable, we use electron density measurements from the SWA-PAS. RPW measures the total ambient bulk plasma while PAS measures the ion distributions entering a particular field of view (FOV). Since we are looking at the ratio of electron densities measured by different instruments onboard Solar Orbiter, we are plotting the instrumental cross calibration against physical state variables of the solar wind. This reveals the physical limits of these instruments as well as the plasma regimes in which they are best aligned.\\

The top left plot on Figure \ref{densitycomparisonplot} shows the ion speed measured by SWA-PAS ranging between 320 and 350\,kms$^{-1}$. To validate the equivalence and interchangeability of the two datasets, the middle and bottom left plot on Figure \ref{densitycomparisonplot} display the electron densities measured both by SWA-PAS and RPW-BIA over 2 hours, and  the ratio between the electron densities simultaneously recorded by both sensors respectively for the 2021 July 24 event. The plot on the top right of Figure \ref{densitycomparisonplot} helps identify tracking biases and sensor saturation. The majority of the events lie closely along the 1:1 diagonal, showing that RPW-BIA and SWA-PAS scale linearly with each other. The plot on the bottom right of Figure \ref{densitycomparisonplot} shows the solar wind speed dependence, which is of particular interest here as the solar wind velocity correlates heavily with temperature and field-of-view mechanics. Despite some localised systematic variations dependent on both electron density and solar wind velocity, the overall ratio $N_{PAS}/N_{RPW}$ remains consistent. The structured variations are well-characterised and do not impact the statistical conclusions of our analysis. Consequently, we demonstrate that the SWA-PAS measurements serve as a highly reliable and sufficient proxy for the RPW-BIA electron density in the absence of data for a relevant event. 

\section{Detailed methodology for the Langmuir wave spectra generation}
\label{appendixB}

The data from RPW-TNR in survey mode used in this project to generate type III dynamic spectra and Langmuir wave spectra is manipulated using the techniques described in \cite{Lorfingetal2023}. The RPW-TNR sensor measures a voltage used to plot radio dynamic spectra (frequency [kHz] against time for different radio intensity [sfu]). Radio dynamic spectra can display solar radio bursts, and if the spacecraft is correctly positioned along the path of propagation of a solar electron beam, it can also show the locally generated Langmuir waves measured by at the spacecraft. If these waves are present, they are visible below the type III burst as more intense patches around the plasma frequency.\\ 

Once the radio dynamic spectrum is generated, we estimate the plasma frequency semi-automatically using the quasi-thermal noise spectrum. We then integrate the spectral power (e.g., \cite{Robinson1993,Ergun1998,Vidojevic2010}) in a broad band (95 to 105\%) around the plasma frequency to produce a Langmuir wave spectrum (Langmuir intensity against time). This is used to determine the level of Langmuir waves grown above the background heliospheric plasma. We identify the peak of the locally generated Langmuir waves below the local plasma frequency as the maximum in the Langmuir wave spectrum for a given Langmuir wave event.

\section{List of events}
\label{appendixC}

\begin{table*}[!htbp]
\caption{List of events.}
\label{tab:events}
\centering
\footnotesize
\begin{tabular}{cccccc}
\hline\hline
Date & Type III onset [UT] & LW onset [UT] & LW end [UT] & Calm onset [UT] & Distance [au] \\
\hline
2020-11-18 & 17:45 & 19:10 & 19:45 & 00:01 & 0.88 \\
2020-11-24 & 13:20 & 14:20 & 15:25 & 09:00 & 0.90 \\
2020-12-10 & 07:15 & 08:10 & 08:20 & 00:01 & 0.83 \\
2020-12-10 & 20:20 & 21:20 & 22:10 & 00:01 & 0.83 \\
2020-12-13 & 08:40 & 10:30 & 11:30 & 21:00 & 0.81 \\
2021-05-09 & 13:50 & 14:20 & 15:10 & 21:00 & 0.92 \\
2021-05-22 & 23:00 & 00:10 & 01:00 & 18:00 & 0.95 \\
2021-05-23 & 04:30 & 05:00 & 05:40 & 00:01 & 0.95 \\
2021-05-23 & 08:00 & 08:50 & 09:10 & 00:01 & 0.95 \\
2021-05-23 & 09:20 & 10:10 & 10:50 & 00:01 & 0.95 \\
2021-05-23 & 11:10 & 11:25 & 11:45 & 00:01 & 0.95 \\
2021-07-24 & 00:10 & 01:25 & 01:40 & 06:00 & 0.82 \\
2021-08-26 & 18:10 & 18:50 & 19:30 & 12:00 & 0.63 \\
2021-10-06 & 03:30 & 04:30 & 05:15 & 00:01 & 0.66 \\
2021-10-09 & 06:40 & 07:00 & 08:00 & 18:00 & 0.68 \\
2021-10-28 & 15:30 & 16:30 & 17:05 & 00:01 & 0.81 \\
2021-12-04 & 13:10 & 14:00 & 14:40 & 00:01 & 1.01 \\
2021-12-06 & 05:35 & 06:30 & 07:15 & 21:00 & 1.01 \\
2022-01-18 & 17:35 & 18:30 & 18:45 & 03:00 & 1.01 \\
2022-04-15 & 02:55 & 03:10 & 04:00 & 00:01 & 0.51 \\
2022-05-08 & 04:20 & 04:50 & 05:45 & 18:00 & 0.76 \\
2022-09-22 & 13:20 & 13:35 & 14:10 & 21:00 & 0.51 \\
2022-12-25 & 06:55 & 07:30 & 07:50 & 15:00 & 0.93 \\
2023-02-28 & 06:15 & 06:45 & 07:10 & 09:00 & 0.74 \\
2023-02-28 & 14:50 & 15:10 & 15:40 & 09:00 & 0.74 \\
2023-07-07 & 17:25 & 18:25 & 19:15 & 12:00 & 0.95 \\
2023-09-11 & 22:20 & 22:40 & 23:00 & 00:01 & 0.57 \\
2024-04-15 & 11:00 & 11:30 & 11:50 & 15:00 & 0.41 \\
2024-05-05 & 18:40 & 19:10 & 19:30 & 23:00 & 0.70 \\
2024-07-27 & 04:25 & 05:40 & 06:15 & 15:00 & 0.89 \\
2024-08-14 & 14:35 & 15:25 & 16:00 & 00:01 & 0.79 \\
2024-10-24 & 07:45 & 08:00 & 08:30 & 20:00 & 0.55 \\
2024-10-30 & 09:30 & 09:40 & 10:15 & 03:00 & 0.64 \\
2024-12-29 & 21:10 & 21:50 & 22:30 & 00:01 & 0.95 \\
2025-01-01 & 01:30 & 02:20 & 03:30 & 18:00 & 0.95 \\
2025-01-02 & 14:00 & 15:30 & 16:15 & 00:01 & 0.95 \\
2025-01-25 & 07:30 & 07:50 & 08:45 & 00:01 & 0.90 \\
2025-01-29 & 12:05 & 13:30 & 13:50 & 03:00 & 0.88 \\
2025-01-31 & 15:50 & 16:00 & 16:50 & 00:01 & 0.86 \\
2025-02-16 & 11:20 & 12:20 & 12:45 & 04:00 & 0.74 \\
2025-04-21 & 17:15 & 17:40 & 17:50 & 22:00 & 0.51 \\
2025-04-27 & 22:15 & 22:30 & 22:50 & 03:00 & 0.58 \\
2025-05-01 & 06:05 & 06:40 & 07:10 & 00:01 & 0.62 \\
2025-05-02 & 02:30 & 03:05 & 03:30 & 00:01 & 0.62 \\
2025-05-09 & 08:50 & 09:30 & 00:00 & 00:01 & 0.71 \\
2025-05-09 & 13:50 & 14:25 & 15:00 & 00:01 & 0.71 \\
2025-05-09 & 16:30 & 17:15 & 17:45 & 00:01 & 0.71 \\
2025-05-09 & 19:30 & 20:00 & 20:30 & 00:01 & 0.71 \\
2025-05-30 & 10:20 & 11:10 & 11:30 & 00:01 & 0.84 \\
2025-06-10 & 06:00 & 06:45 & 07:45 & 13:00 & 0.89 \\
2025-06-15 & 05:20 & 06:30 & 07:30 & 00:01 & 0.90 \\
2025-06-20 & 15:50 & 16:05 & 17:30 & 03:00 & 0.90 \\
2025-06-22 & 06:05 & 06:20 & 07:25 & 03:00 & 0.90 \\
2025-06-29 & 04:45 & 04:50 & 06:30 & 00:01 & 0.90 \\
\hline
\end{tabular}
\end{table*}

\end{appendix}

\end{document}